\documentclass[aip,cha,reprint,amsmath,amssymb,nofootinbib]{revtex4-2}
\usepackage{graphicx}
\usepackage{amsthm}
\usepackage{bm}
\newtheorem{theorem}{Theorem}
\newtheorem{corollary}[theorem]{Corollary}
\newtheorem{proposition}[theorem]{Proposition}

\begin{document}

\title{A Farey Formula for the Chance Rate of Cardiorespiratory Locking}

\author{Unnikrishna Pillai}
\email{up240@nyu.edu}
\thanks{The following article has been submitted to \emph{Chaos}. After it is
published, it will be found at https://pubs.aip.org/aip/cha. Copyright 2026
Unnikrishna Pillai. This article is distributed under a Creative Commons
Attribution-NonCommercial-NoDerivs 4.0 International (CC BY-NC-ND) License,
https://creativecommons.org/licenses/by-nc-nd/4.0/.}
\affiliation{Department of Electrical and Computer Engineering, Tandon School of
Engineering, New York University, Brooklyn, New York 11201, USA}

\date{27 November 2026}

\begin{abstract}
Studies of integer locking between heartbeat and breathing count the windows in which
the two rhythms hold a ratio of small integers. Uncoupled rhythms also hold such ratios
by chance, and this paper derives in closed form the chance rate that earlier work has
only measured with surrogate data. A window is declared locked when the generalized
phase difference drifts by less than a tolerance. For uncoupled rhythms this happens
exactly when the frequency ratio lies in an interval around a fraction, with a width set
by the tolerance, the denominator and the window length. The intervals up to a given
order are centered on the Farey fractions of that order, and the chance rate is the
probability that the ratio falls in their union. This rate grows linearly with the order
and the tolerance, falls inversely with the window length and reaches one at the order
that Dirichlet's theorem fixes. The same intervals give the mean lock count and, with the correlation between windows, its variance. They also give the Farey-neighbor succession of reported ratios under slow drift and the length of chance epochs. The intervals have the geometry of an Arnold tongue chart, and
respiratory modulation of the heart rate changes the count only by rescaling the window ratios. Simulation and three public databases of electrocardiogram and
respiration recordings, at rest, during music and in sleep, confirm the theory. As the formula predicts, with a search up to denominator ten a large fraction of short
windows appears locked even when the two rhythms are uncoupled.
\end{abstract}

\maketitle

\textbf{Whether the heart and the lungs lock to each other at ratios of small integers
has been argued for three decades from counts of locked windows in synchrograms. The
argument has always needed surrogate data to say how many windows two uncoupled rhythms
would lock on their own. The answer lies in the theory of rational approximation,
because a window is locked exactly when the frequency ratio falls in a short interval
around a Farey fraction. The chance rate of a detector that tests the net phase drift is
the probability of the union of those intervals. This paper gives that rate in closed
form, together with the chance behavior of the lock count, the sequence of reported
ratios and the epoch lengths. The chance set has the geometry of an Arnold tongue chart,
with the search parameters in the part of the coupling. With a search up to denominator
ten, a quarter of the short windows of resting recordings appears locked even when the
two rhythms are uncoupled. With nothing fitted, the formula predicts the chance rate for
18 of the 20 subjects of a second cohort, and it says at what order a count has power.}

\section{Introduction}
\label{sec:intro}
Whether the heart and the lungs lock to each other at ratios of small integers is a
question of long standing, and the evidence for it rests on counting. Sch\"afer \emph{et
al.} \cite{schafer1998,schafer1999} introduced the cardiorespiratory synchrogram, which
plots the respiratory phase at each heartbeat and shows locking as horizontal lines that
persist breath after breath. They found epochs of locking at three, four and five
heartbeats per breath in resting subjects, with transitions between ratios. Tass
\emph{et al.} \cite{tass1998} and Pikovsky, Rosenblum and Kurths \cite{pikovsky2001}
developed the detection of such $n$:$m$ phase locking from noisy data for coupled
oscillators in general, and Glass \cite{glass2001} reviewed its physiological reading.
The same counts have served for the coupling of heartbeat to stride in walking and
running \cite{cerqueira2017}.

At rest the heart beats about three to five times per breath, and the ratio moves with
the state of the body. Exercise raises both rates and holds the ratio in the same band,
while breathing may lock to the stride instead \cite{pikovsky2001}. Fever raises the two
together, while disease, drugs and sleep move them apart. The ratio of a recording
occupies a band that depends on posture, activity, age and health. The more of that band
the fractions of small denominators cover, the less a locked window says about coupling.

Two rhythms with no coupling also produce locked windows whenever the ratio of their
frequencies lies close to a fraction with a small denominator. The phases then keep a
fixed relation for as long as the ratio stays there, and surrogate data have been used
to measure the size of this effect. Toledo \emph{et al.} \cite{toledo2002} built
surrogates without cardiorespiratory coupling from their recordings and found locking in
them too, with shorter epochs than in the genuine data. The ratio of genuine to
surrogate locking depends on the epoch length \cite{bartsch2007}, and the usual
detectors report locking even between subjects who ran on different days
\cite{cerqueira2017}. Van Leeuwen \emph{et al.} \cite{vanleeuwen2003} found as many
locked epochs in surrogates as in genuine pairs of fetal and maternal heart rhythms.
This literature gives no closed-form chance rate for a locking detector. Its surrogates stand in for a rule from the theory of rational approximation. There the Farey
sequence
and the theorems of Dirichlet and Hurwitz describe exactly how close a real number comes
to fractions of bounded denominator \cite{hardy2008}.

This paper derives that rule for windows of a fixed number of breathing cycles. A window
is declared locked at a fraction when the generalized phase difference of the two
rhythms drifts over it by less than a tolerance. For uncoupled rhythms with a steady
frequency ratio, this happens exactly when the ratio lies in an interval around the
fraction. The half-width of that interval is the tolerance divided by the denominator
and the window length. Up to a given order these intervals surround the Farey fractions
of that order, and the probability of their union is the chance rate. The paper proves
that this rate grows linearly with the order and the tolerance and falls inversely with
the window length. Every denominator contributes a comparable share, and Dirichlet's
theorem fixes the order beyond which every window locks.

A locking study also reports the count of locked windows, the sequence of ratios and the
epoch lengths. The paper derives the chance behavior of all three, including the
variance of the count. When the ratio drifts slowly, the reported ratios succeed one
another as Farey neighbors, and the epochs shorten in proportion to the denominator.
Respiratory modulation of the heart rate, a coupling without locking, enters the count
only by rescaling the window ratios.

Simulation tests the theory, and so do resting recordings from the Fantasia database
\cite{iyengar1996,goldberger2000}, where time-shifted pairings of each subject's own
rhythms serve as uncoupled controls and supply the ratio density. Two more public
databases extend the test to a second cohort at rest during music \cite{garcia2013} and
to overnight polysomnograms \cite{ichimaru1999}. At order ten the genuine pairings lock
at the chance rate, with a weak excess in one Fantasia subject. That subject stands well
above its null in a second search at order one, the low order the formula leads to, and
also under the range criterion.

Section~\ref{sec:model} defines the detector and the null model, and
Section~\ref{sec:farey} derives the Farey rate, the Dirichlet order and the capture
order. Section~\ref{sec:counts} gives the count variance, the transition rule and the
epoch lengths, and Sections~\ref{sec:sim} and \ref{sec:data} test the theory by
simulation and on the recordings. Finally, Section~\ref{sec:disc} draws the consequences
for the design of a study.

\section{Detector and Null Model}
\label{sec:model}
\begin{figure}[!t]
\centering
\includegraphics[width=\columnwidth]{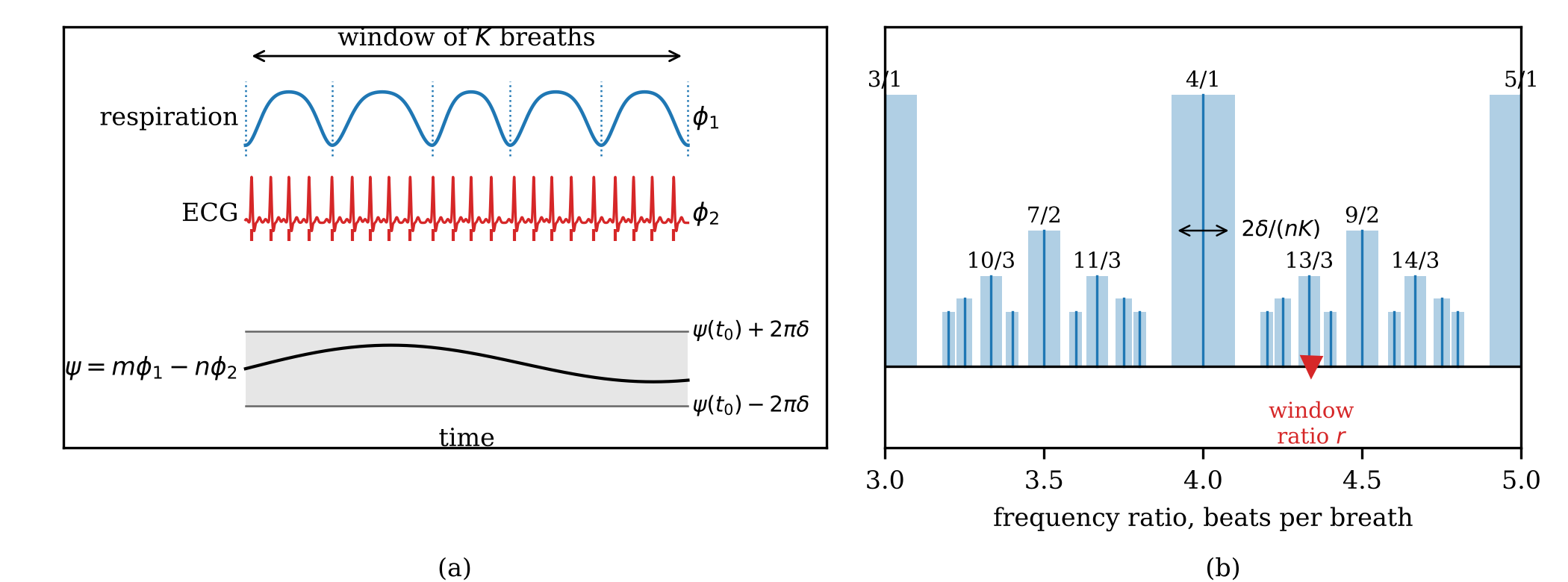}
\caption{(a) Schematic of a window of $K$ breaths, with a respiration trace, an electrocardiogram (ECG) with its beats, and an illustrative generalized phase difference
$\psi$. The difference ends within $2\pi\delta$ of its starting value, so the drift
criterion declares the window locked, and the band marks the tolerance at the two ends.
(b) Schematic of the ratios locked by chance, with an interval of half-width
$\delta/(nK)$ around every fraction $m/n$ up to denominator five. The range is three to
five beats per breath, and the interval widths are exaggerated for visibility. A window
whose ratio falls in an interval is declared locked at that fraction.}
\label{fig:scheme}
\end{figure}

Fig.~\ref{fig:scheme} shows the detector and the null model. A window spans $K$ breaths,
and the generalized phase difference of the two rhythms is read at its two ends. The
window is declared locked at a fraction when that difference drifts by less than the
tolerance, as in Fig.~\ref{fig:scheme}(a). The decision depends on the window ratio
alone, and the ratios that lock by chance form intervals around the Farey fractions in
Fig.~\ref{fig:scheme}(b), narrower for larger denominators.

Let $\phi_1(t)$ be the unwrapped phase of the slow rhythm, breathing, and $\phi_2(t)$
that of the fast rhythm, the heartbeat, each advancing by $2\pi$ per cycle. A window
covers $K$ cycles of the slow rhythm, from a cycle start $t_0$ to the cycle start
$t_K$. The window ratio
\begin{equation}
r=\frac{\phi_2(t_K)-\phi_2(t_0)}{2\pi K}
\label{eq:r}
\end{equation}
is the number of heartbeats per breath averaged over the window. A lock at the ratio
$m\!:\!n$, with $m$ heartbeats for every $n$ breaths and $m/n$ in lowest terms, means
that the generalized phase difference
\begin{equation}
\psi(t)=m\,\phi_1(t)-n\,\phi_2(t)
\label{eq:psi}
\end{equation}
stays nearly constant over the window \cite{tass1998}. The detector used here declares
the lock when the net drift is small,
\begin{equation}
\bigl|\psi(t_K)-\psi(t_0)\bigr|\le2\pi\delta ,
\label{eq:drift}
\end{equation}
with a tolerance $\delta$ measured in cycles.

The synchrogram criterion, called the range criterion below, is stricter, since it asks
the stroboscopic phases to stay within a band over the whole window. It requires the
range of $\psi$, over the two ends of the window and the beats within it, to be at most
$2\pi\delta$. That range is at least the net drift, so every window locked by the
synchrogram criterion is also locked by \eqref{eq:drift}. This makes the chance rate of \eqref{eq:drift} an upper bound for that of any stricter criterion. The detector
searches the fractions $m/n$ in lowest terms with $1\le n\le M$ that lie in the range of ratios of the recording. It declares a lock when some fraction passes.
By \eqref{eq:r} and \eqref{eq:psi},
$\psi(t_K)-\psi(t_0)=2\pi K(m-nr)$, so \eqref{eq:drift} holds exactly when
\begin{equation}
\Bigl|r-\frac mn\Bigr|\le\frac{\delta}{nK}.
\label{eq:interval}
\end{equation}
By \eqref{eq:interval} the drift criterion tests only how close the window ratio lies to
a fraction. Whether the phase difference stays nearly constant throughout the window is
a separate question, which the range criterion asks.

The null model is a pair of uncoupled rhythms whose window ratio $r$ is a random
variable, with a probability density $p(r)$ on an interval $[r_1,r_2]$ and zero outside
it. The density is an input and not a result of the dynamics, since it changes with
posture, activity and age. For a recording it comes from pairings known to carry no
coupling, such as the heartbeat of a subject paired with the same subject's breathing
shifted in time. A shift long enough to remove the coupling also removes any slow
variation the two rates share, and this makes the shifted density somewhat broader than
the genuine one. The length of the shift is part of the null as well.

\section{The Farey Rate}
\label{sec:farey}
The Farey sequence of order $M$ is the list, in increasing order, of the fractions in
lowest terms with denominator at most $M$ \cite{hardy2008}. Two fractions $m/n<m'/n'$
that are neighbors in the sequence satisfy $m'n-mn'=1$, so their distance is $1/(nn')$,
and the denominators of neighbors sum to at least $M+1$. Let $F_M$ be the set of its
members in $[r_1,r_2]$, and let $\varphi(n)$ be Euler's function, the number of
integers from one to $n$ coprime to $n$.

\begin{theorem}
\label{thm:rate}
Under the null model the probability that a window is declared locked at some ratio
with denominator at most $M$ is
\begin{equation}
P_M=\int_{S_M}p(r)\,dr,\quad
S_M=\bigcup_{m/n\in F_M}\Bigl[\frac mn-\frac{\delta}{nK},\frac mn+\frac{\delta}{nK}\Bigr]\!,
\label{eq:PM}
\end{equation}
where every interval is intersected with $[r_1,r_2]$. If $M\le K/(2\delta)$ the
intervals are disjoint, their probabilities add, and
\begin{equation}
P_M=\sum_{m/n\in F_M}\int_{m/n-\delta/(nK)}^{m/n+\delta/(nK)}p(r)\,dr .
\label{eq:sum}
\end{equation}
If $p$ has a bounded derivative and vanishes at $r_1$ and $r_2$, then as $K$ grows with
$\delta$ and $M$ fixed,
\begin{equation}
P_M=\frac{2\delta}{K}\sum_{n=1}^{M}\frac1n\sum_{\substack{m\ \mathrm{coprime\ to}\ n\\ m/n\in[r_1,r_2]}}p\Bigl(\frac mn\Bigr)+O\Bigl(\frac{1}{K^2}\Bigr).
\label{eq:asym}
\end{equation}
If $p$ does not vanish at the ends, the remainder is $O(1/K)$, and it returns to
$O(1/K^2)$ once fractions within $\delta/(nK)$ of $r_1$ or $r_2$ enter with their
clipped widths.
For $p$ uniform on $[r_1,r_2]$ and
large $M$ the sum gives
\begin{equation}
P_M\approx\frac{2\delta}{K}\sum_{n=1}^{M}\frac{\varphi(n)}{n}\approx\frac{12\,\delta M}{\pi^2K},
\label{eq:linear}
\end{equation}
up to the corrections at the ends of the range and the merging of intervals.
\end{theorem}

\begin{proof}
The window is locked at $m/n$ exactly when $r$ lies in the interval of
\eqref{eq:interval}, so some fraction in $F_M$ passes exactly when $r\in S_M$, which
gives \eqref{eq:PM}. Two intervals of $S_M$ overlap only if their centers are closer
than the sum of their half-widths. For neighbors in the Farey sequence the distance is
$1/(nn')$ and the half-widths sum to $\delta(n+n')/(nn'K)$, so the intervals are
disjoint when $\delta(n+n')\le K$. Since $n+n'\le2M$, this holds for every pair of
neighbors once $M\le K/(2\delta)$.
Disjoint neighbors keep the intervals in the order of their centers, so the intervals of fractions that are not neighbors are disjoint too, which gives \eqref{eq:sum}. Each interval in \eqref{eq:sum} that lies inside the range has length $2\delta/(nK)$,
and the mean value theorem gives \eqref{eq:asym}. The intervals cut by $r_1$ or $r_2$
contribute $O(1/K)$ unless $p$ vanishes there. For uniform $p=1/(r_2-r_1)$, the inner
sum in \eqref{eq:asym} is $p$ times the count of fractions $m/n$ in lowest terms, with
denominator $n$, that lie in $[r_1,r_2]$. This count is $(r_2-r_1)\varphi(n)$, with an
error no larger than the number of divisors of $n$. The sum of these errors over $n$,
weighted by $1/n$, is of order $\log^2M$ \cite{hardy2008}, which gives the first form of
\eqref{eq:linear}. The sum of $\varphi(n)/n$ up to $M$ equals $6M/\pi^2+O(\log M)$
\cite{hardy2008}, which gives the second.
\end{proof}

The chance rate grows linearly with the order $M$ and the tolerance $\delta$ and falls
inversely with the window length $K$. In the linear law the three parameters enter only
through the combination $\delta M/K$.

\begin{corollary}
\label{cor:dir}
Let $M+1\ge K/\delta$, and let the search include every fraction with denominator at
most $M$ within one half beat per breath beyond the range of ratios. Then every window
is declared locked at some ratio with denominator at most $M$, whatever the ratio $r$.
\end{corollary}

\begin{proof}
Dirichlet's approximation theorem \cite{hardy2008} states that for every real $r$ and
every integer $M\ge1$ some $n$ with $1\le n\le M$ has $|nr-m|\le1/(M+1)$ for an integer
$m$. Dividing by $n$, $|r-m/n|\le1/(n(M+1))\le\delta/(nK)$, which is
\eqref{eq:interval}, and $|r-m/n|\le1/(M+1)\le1/2$ places the fraction inside the
search. If $m/n$ is not in lowest terms the reduced fraction passes with a smaller
denominator.
\end{proof}

The critical order $K/\delta-1$ is where the search loses all meaning, and the chance
rate has already reached one half at about two fifths of that order, by
\eqref{eq:linear}.

\begin{corollary}
\label{cor:denom}
Under the null model let $M\le K/(2\delta)$, and let $p$ have a bounded derivative and
vanish at $r_1$ and $r_2$. The probability that a window is declared locked at a ratio
with denominator exactly $n$ is $(2\delta/(nK))\sum_m p(m/n)+O(K^{-2})$, where the sum
runs over the numerators coprime to $n$ in the range. If $p$ does not vanish at the
ends, the same holds once the fractions within $\delta/(nK)$ of an end enter with their
clipped widths. For uniform $p$ the probability is $2\delta\varphi(n)/(nK)$ up to the
edges of the range.
\end{corollary}

Each denominator takes a share of the chance locks in proportion to $\varphi(n)/n$,
which lies between about one quarter and one for every denominator below 100. Among the
individual ratios the ones with small denominators are the likeliest, so a reported
preference for them is not by itself evidence of coupling.

\emph{Capture order.} For a fixed ratio $r$, the capture order $M(r)$ is the smallest
denominator at which the detector declares a lock. It is the least $n$ with
$\|nr\|\le\delta/K$, where $\|y\|$ is the distance from $y$ to the nearest integer.
Dirichlet's theorem gives $M(r)<K/\delta$ for every $r$ when $K/\delta>1$, and the
ratios hardest to approximate are the golden ratio and its integer translates. Their
best approximations are the convergents, whose denominators are the Fibonacci numbers.
Over the convergents $n\|nr\|$ is least at $n=1$, where it equals $(3-\sqrt5)/2$, and it
tends to $1/\sqrt5$, the constant of Hurwitz's theorem \cite{hardy2008}. For these
ratios $n\|nr\|\ge0.38$ at every $n$, since an $n$ between two convergent denominators
approximates no better than the smaller of them, and so $M(r)\ge0.38K/\delta$. The
capture order is the first Fibonacci number $n$ at which $\|nr\|$ drops below
$\delta/K$. Since $\|nr\|$ is close to $1/(\sqrt5n)$ at large Fibonacci numbers, for
small $\delta/K$ this happens once $n$ passes the Hurwitz order $K/(\sqrt5\delta)$.
Consecutive Fibonacci numbers grow by a factor close to the golden ratio, so the capture
order lies between the Hurwitz order and about the golden ratio times that order.

Under the null model the distribution of the capture order is the increment of the Farey
rate, $\Pr\{M(r)=n\}=P_n-P_{n-1}$. By \eqref{eq:asym} it is close to
$2\delta\varphi(n)/(nK)$ while the intervals are disjoint, and it falls to zero at the
Dirichlet order as they merge. For a ratio uniform between three and six beats per
breath, about half of the ratios are still not captured at the Hurwitz order.

\emph{Tongues and staircase.} The chance set has the shape of an Arnold tongue chart in
the plane of the ratio $r$ against $\delta/K$, where $\delta/K$ plays the part of the
coupling. The window is declared locked at $m/n$ inside the wedge
$|r-m/n|\le(\delta/K)/n$, a tongue with its tip on the fraction. Its width grows with
$\delta/K$ and falls with the denominator, as the Arnold tongues of a weakly coupled
circle map grow with the coupling and shrink with the denominator \cite{pikovsky2001}.

\begin{figure}[!t]
\centering
\includegraphics[width=\columnwidth]{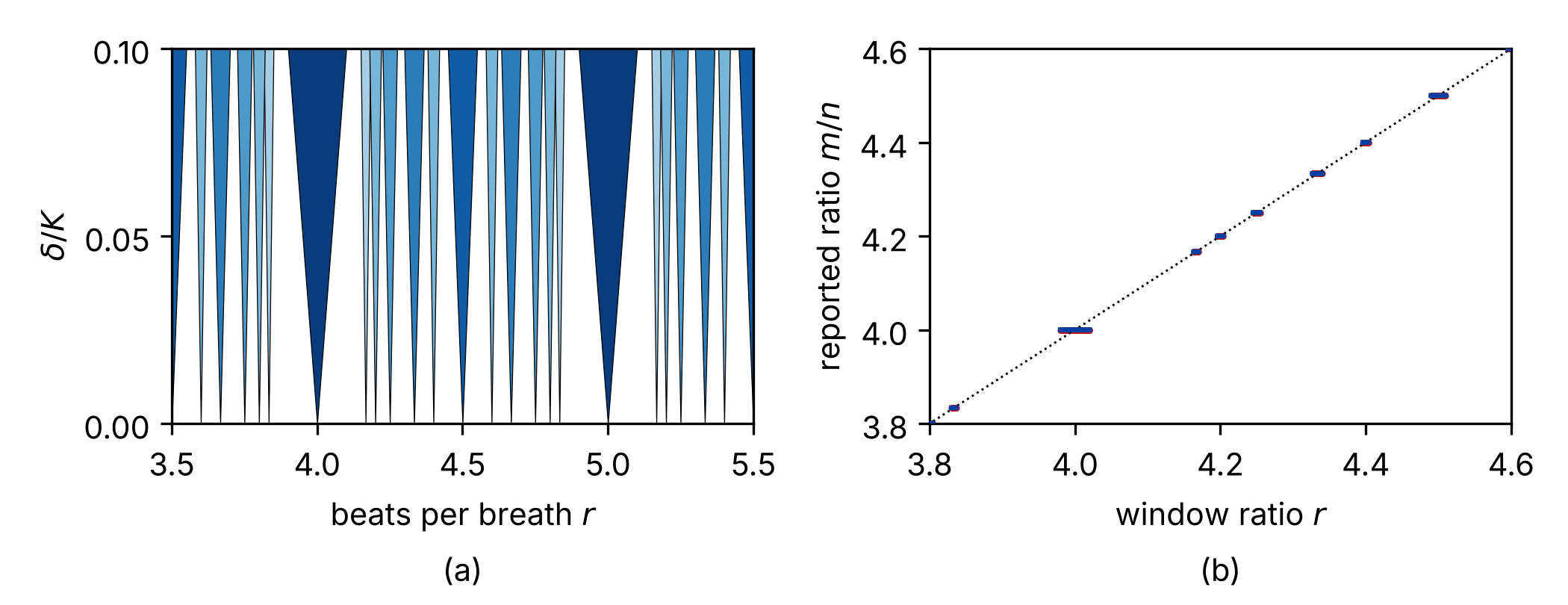}
\caption{(a) Chance tongues of the detector in the plane of beats per breath against
$\delta/K$, for the Farey fractions up to denominator six. A darker shade marks a
smaller denominator, and inside a tongue the window is declared locked at its fraction.
(b) Staircase of the detector, the reported ratio against the window ratio, at
$\delta/K$ equal to $1/50$ for the fractions up to denominator six. The dots are the ratios reported when one Fantasia subject's breathing is paired with another's heartbeat, at five breaths per window and a tolerance of a tenth of a cycle. The diagonal is dotted.}
\label{fig:tongue}
\end{figure}

Fig.~\ref{fig:tongue}(a) draws the tongues up to denominator six, with a darker shade
for a smaller denominator. By Corollary~\ref{cor:dir} the tongues up to order $M$ cover
the whole axis at the height $\delta/K=1/(M+1)$. At a fixed $\delta/K$ the reported
ratio is a staircase in the true ratio, flat at the value $m/n$ on each interval
\eqref{eq:interval}, with no lock reported between the intervals. It is an incomplete
devil's staircase whose steps are the Farey fractions with widths $2\delta/(nK)$, and
its gaps close at the Dirichlet order. Fig.~\ref{fig:tongue}(b) draws the staircase for
five breaths per window, a tolerance of a tenth of a cycle and the fractions up to
denominator six. The ratios that the detector reported when one subject's breathing was
paired with another's heartbeat fall on the steps, as the identity \eqref{eq:interval}
requires.

\section{Counts, Transitions and Epochs}
\label{sec:counts}
Besides a rate, a study reports a count of locked windows, the sequence of ratios it saw
and the length of the epochs over which a ratio held. The Farey intervals fix the chance
behavior of each, which depends on how far the window ratio moves from one window to the
next. That change is compared with the width $2\delta/(nK)$ of the intervals and with
the gaps between them. In the slow regime the change is small against both, the ratio
crosses the staircase of Fig.~\ref{fig:tongue}(b) step by step, and consecutive windows
are strongly dependent. In the fast regime the change exceeds both, and consecutive
windows lock nearly independently.

\emph{The count.} Let $I_w$ be the lock indicator of window $w$ and $L=\sum_w I_w$ the
count over $W$ windows stepped by one breath. Let the null probability $P_M$ be fixed
and the indicator process stationary, so that each $I_w$ has mean $P_M$. The variance of
the count is
\begin{equation}
\operatorname{Var}L=WP_M(1-P_M)\,\tau,\qquad
\tau=1+2\sum_{i=1}^{W-1}\Bigl(1-\frac{i}{W}\Bigr)\rho_i,
\label{eq:var}
\end{equation}
where $\rho_i$ is the correlation of the indicators of windows $i$ breaths apart,
and $W/\tau$ is the effective number of windows.
Windows $K$ or more breaths apart share
no breath, so $\rho_i$ for $i\ge K$ comes only from the wander of the ratio. The
test for coupling is the standardized excess
\begin{equation}
z=\frac{L-WP_M}{\sqrt{WP_M(1-P_M)\tau}} .
\label{eq:z}
\end{equation}
By \eqref{eq:interval} the indicators of a recording are a function of its own window
ratios. If $P_M$ is computed from the density of those same ratios, it only reproduces
the count, apart from smoothing, and the test has no power. The density, and with it
$P_M$ and $\tau$, must come from pairings of the same rhythms that carry no coupling.
The spread of $z$ over such pairings calibrates the test, since fitting $P_M$ to a
finite null sample adds variance that \eqref{eq:var} does not contain.

\emph{Transitions.} In the slow regime the sequence of reported ratios is constrained by
the order of the Farey intervals on the axis.

\begin{proposition}
\label{prop:trans}
Let $M\le K/(2\delta)$, and let the detector report the smallest denominator where
several fractions pass. Let the window ratio change from one window to the next by less
than both the smallest interval width $2\delta/(MK)$ and the smallest gap between
consecutive intervals of $S_M$.
Then any two consecutive
distinct reported ratios are neighbors in the Farey sequence of order $M$, and their
denominators sum to at least $M+1$.
\end{proposition}

\begin{proof}
By Theorem~\ref{thm:rate} the intervals of $S_M$ do not overlap, so they follow one
another along the axis in the same order as the Farey fractions at their centers. A
ratio that changes by less than every interval width cannot jump over an interval. If it
also changes by less than every gap, it cannot pass from one interval to the next
without landing in the gap between them, where no lock is reported. The next distinct
ratio reported then belongs to the interval adjacent to the one just left, and the
centers of adjacent intervals are Farey neighbors. The denominators of Farey neighbors
of order $M$ sum to at least $M+1$ \cite{hardy2008}.
\end{proof}

For $M\ge2$ a slowly drifting ratio therefore never passes directly from one integer
number of beats per breath to the next. It visits the fractions between them in Farey
order, and from an integer it must first pass through the fraction with the largest
denominator in the search. In the slow regime, transitions through intermediate
fractions are the signature of the staircase and not of a physiological mechanism. The
proposition concerns consecutive distinct reports, after the unlocked windows and the
repeats are removed. In the fast regime chance alone makes some transitions join Farey
neighbors. In the resting recordings independent draws from the reports would give about
one such transition in six. The shifted pairings analyzed below show about one in four,
because consecutive windows overlap.

\emph{Epochs.} An epoch is a maximal run of consecutive windows reporting the same
ratio. In the slow regime its length is the time the ratio spends inside one interval.

\begin{proposition}
\label{prop:epoch}
Let the window ratio move by a step of fixed size $s$ per window, with $s$ small against
the interval widths. For a steady drift the mean epoch length at denominator $n$ is
$2\delta/(nKs)$ windows to leading order in $s$. For the symmetric walk with steps of
$+s$ or $-s$ with equal probability the mean epoch length at denominator $n$ is again
$2\delta/(nKs)$ to leading order in $s$. In both
cases chance epochs at denominator $n$ are shorter than those at denominator one by a
factor close to $n$ when $s$ is small against the intervals.
\end{proposition}

\begin{proof}
Under a steady drift the ratio crosses an interval of width $2\delta/(nK)$ in
$2\delta/(nKs)$ steps, up to one step of rounding at each end. A random walk that has just entered the interval stands one step from the last site outside the edge it crossed. The first site outside the other edge lies $2\delta/(nKs)$ steps away, up to one step. The expected number of steps before the walk leaves is the product of these two distances in steps \cite{feller1968}, which is $2\delta/(nKs)$ up to terms of order one.
\end{proof}

In the fast regime consecutive windows lock nearly independently, so the length of a
chance epoch has a geometric distribution. If $q$ is the probability that the next
window reports the same fraction, an epoch lasts at least $l$ windows with probability
$q^{\,l-1}$. A reported epoch of several windows is evidence against chance only to the
extent that this probability is small.

\section{Simulation}
\label{sec:sim}
\begin{figure}[!t]
\centering
\includegraphics[width=\columnwidth]{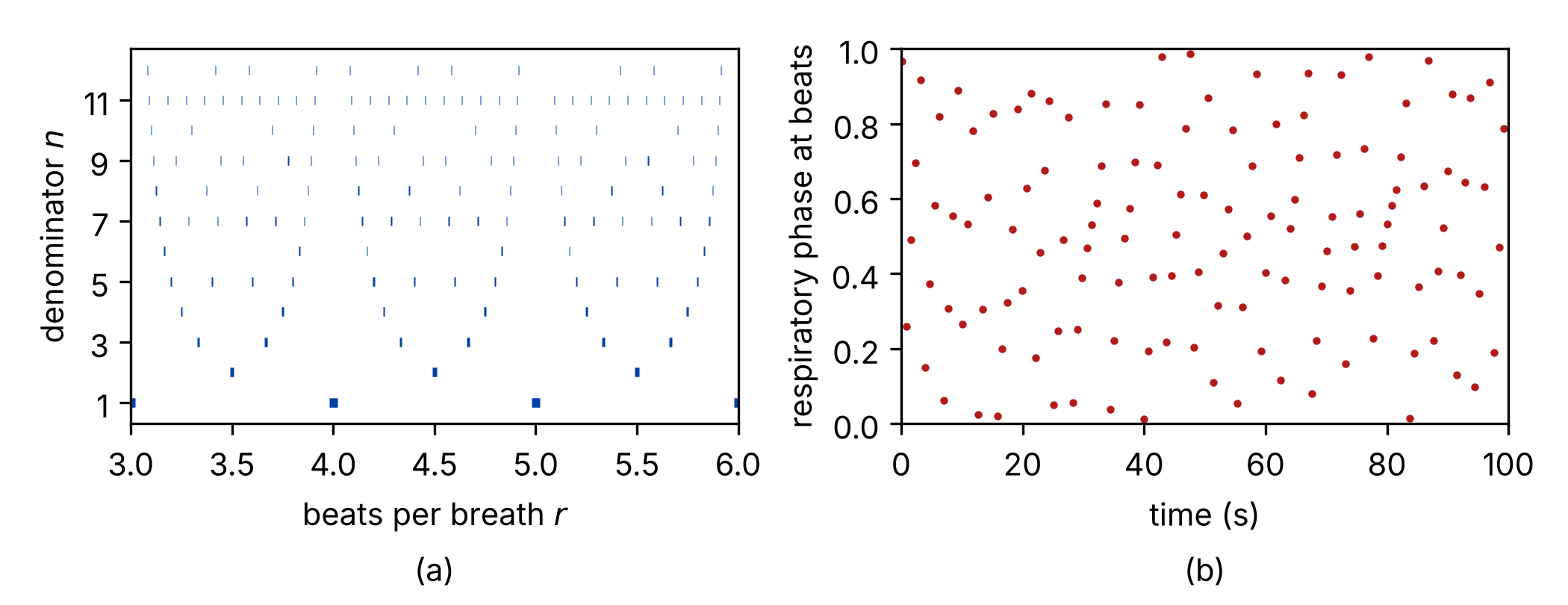}
\caption{(a) Intervals of beats per breath that lock a five-breath window by chance at a ratio with the given denominator. The tolerance is a tenth of a cycle.
(b) Synchrogram of 100 seconds of a resting recording from the Fantasia
database, the respiratory phase at each heartbeat in cycles.}
\label{fig:chart}
\end{figure}

Fig.~\ref{fig:chart}(a) shows the chance intervals of \eqref{eq:interval} on the axis of
heartbeats per breath, for windows of five breaths and a tolerance of a tenth of a
cycle. The intervals are grouped by denominator, and they become narrower as the
denominator grows and fill the axis in the pattern of the Farey tree.
Fig.~\ref{fig:chart}(b) shows a synchrogram from one of the Fantasia recordings analyzed
below, the respiratory phase at each heartbeat over 100 seconds of rest. It has
none of the horizontal lines that a sustained lock would produce.

\begin{figure}[!t]
\centering
\includegraphics[width=0.62\columnwidth]{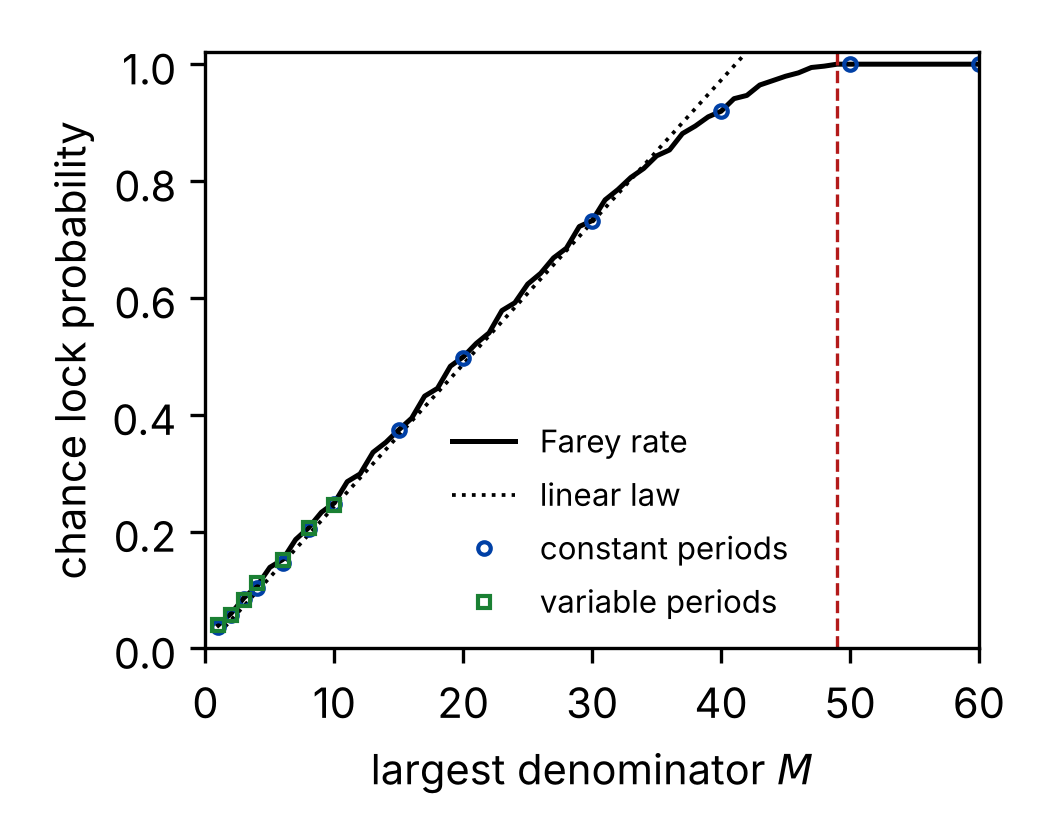}
\caption{Chance lock probability against the largest denominator searched, for a ratio
uniform between three and six beats per breath. Each window has five breaths, and the
tolerance is a tenth of a cycle. The solid curve is the Farey rate \eqref{eq:PM}, and
the dotted line is the linear law \eqref{eq:linear}. The circles are a simulation with
constant periods and the squares one with variable periods, and the dashed line marks
the Dirichlet order of Corollary~\ref{cor:dir}.}
\label{fig:sim}
\end{figure}

Fig.~\ref{fig:sim} compares the Farey rate \eqref{eq:PM} with simulation for a ratio
uniform between three and six beats per breath, with the same window and tolerance as in
Fig.~\ref{fig:chart}(a). The first simulation draws the ratio and applies
\eqref{eq:interval} directly, while the second generates breath and heartbeat times with
lognormal periods and applies \eqref{eq:drift}. The coefficients of variation of these
periods are 0.3 for breathing and 0.05 for the heartbeat, as in the recordings below.
Both simulations agree with the formula at every order shown. The linear law
\eqref{eq:linear} follows the exact rate until the intervals begin to merge, and the
rate reaches one at the Dirichlet order of Corollary~\ref{cor:dir}. In the second
simulation the range criterion declared no window locked at any order. The periods vary
enough within a window to move $\psi$ by more than the tolerance, even when the ratio
sits on a fraction. At this tolerance the range criterion is almost immune to chance
locks, but it is equally blind to coupling that does not hold the phases within a tenth
of a cycle.

\begin{figure}[!t]
\centering
\includegraphics[width=\columnwidth]{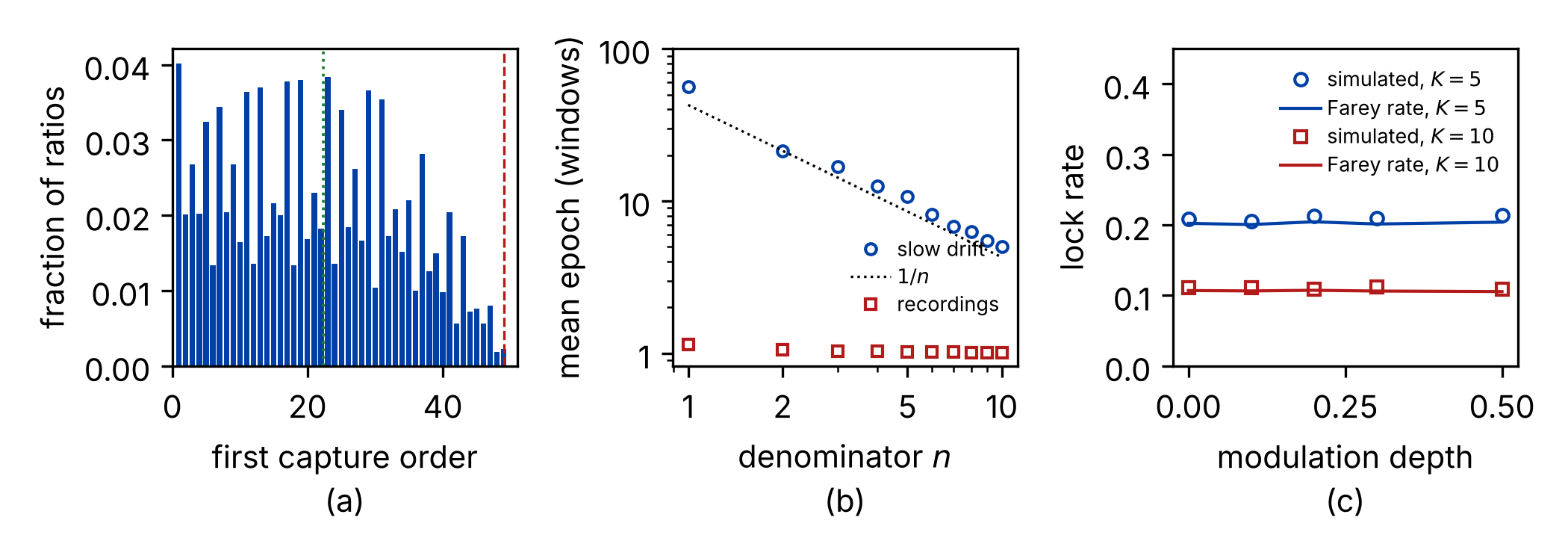}
\caption{(a) Distribution of the first capture order for a ratio uniform between three
and six beats per breath, with the Hurwitz order dotted and the Dirichlet order dashed.
Each window has five breaths, and the tolerance is a tenth of a cycle. (b) Mean epoch
length against the denominator of the reported ratio. Circles are a slow Gaussian random walk in simulation, and the dotted line is the $1/n$ law. Squares pair the breathing of one Fantasia subject with the heartbeat of another. (c) Lock rate at order ten against the depth of a sinusoidal modulation
of the heart rate by the respiratory phase, at the same tolerance. Symbols are the
simulation at five and ten breaths per window, and lines are the Farey rate of the
simulated ratio distribution.}
\label{fig:regime}
\end{figure}

Fig.~\ref{fig:regime}(a) shows the distribution of the capture order, computed on a fine
regular grid of ratios between three and six, with the Hurwitz and Dirichlet orders
marked. Until the intervals begin to merge, the distribution follows $\varphi(n)/n$,
high at the primes and low at the even numbers, and it ends at the Dirichlet order.

Fig.~\ref{fig:regime}(b) shows the mean epoch length against the denominator for a slow
random walk of the ratio, beside pairings of different subjects from the recordings
analyzed below. The walk has Gaussian steps of 0.001 beats per breath per window, which
are unbounded and so outside Propositions~\ref{prop:trans} and \ref{prop:epoch}. Every
transition still joined Farey neighbors, and the epochs fall roughly like $1/n$ from
denominator two to ten. The recordings lie in the fast regime, where the epochs are
little longer than one window.

\begin{figure}[!t]
\centering
\includegraphics[width=0.75\columnwidth]{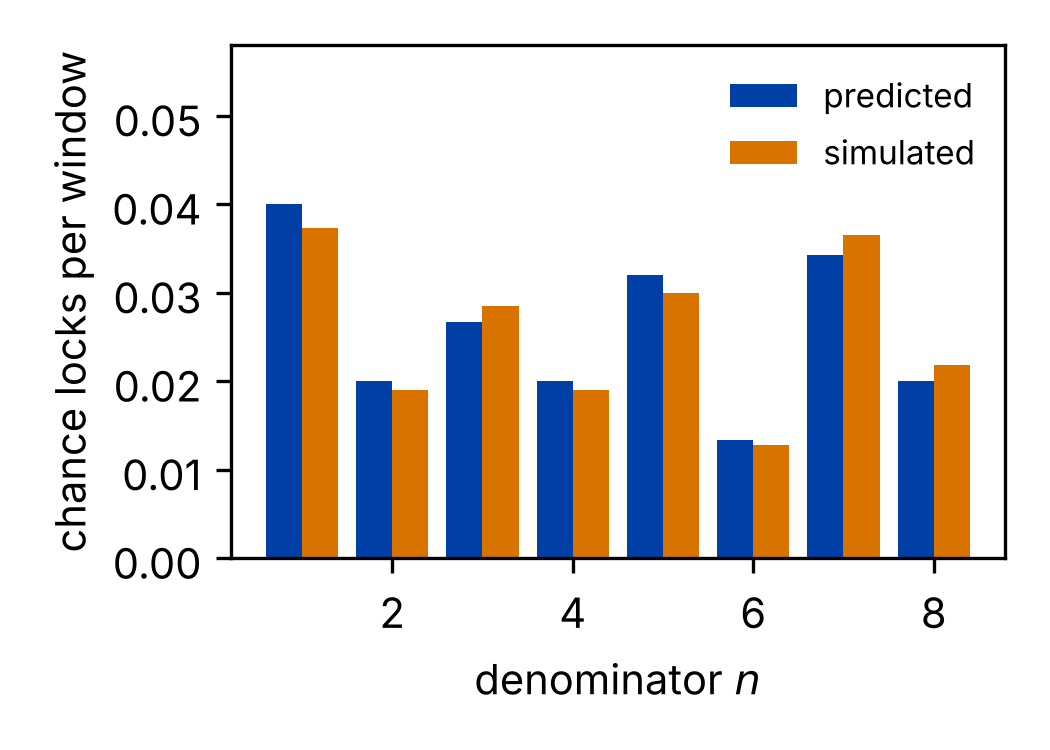}
\caption{Chance locks per window by denominator of the locked ratio, predicted by
Corollary~\ref{cor:denom} and simulated. The ratio is uniform between three and six
beats per breath, with five breaths per window and a tolerance of a tenth of a cycle.}
\label{fig:denom}
\end{figure}

Fig.~\ref{fig:denom} shows how the chance locks of the first simulation divide among the
denominators up to eight, beside the prediction of Corollary~\ref{cor:denom}. The shares
follow $\varphi(n)/n$, with dips at the even denominators, deepest at six.

\emph{Modulation without locking.} The heart rate rises during inspiration and falls
during expiration. A genuine pairing carries this coupling from breathing to heartbeat
even when the two rhythms do not lock, and the drift criterion does not see it.

\begin{proposition}\label{prop:rsa}
Let the heartbeat phase advance during breath $k$ at a rate $f_k\,(1+g(\phi_1(t)))$,
where $g$ is any function of the respiratory phase with period $2\pi$. Let $f_k$, the
unmodulated rate, be constant over a breath and free to change between breaths, and let
every breath map its phase to time in the same way. Then the modulation multiplies the
window ratio of every window by the same constant. The lock decision of \eqref{eq:drift}
is a function of the rescaled ratio alone, and the lock rate is the Farey rate of the
rescaled ratio distribution.
\end{proposition}
\begin{proof}
Over breath $k$ of duration $B_k$ the modulated phase advance is $2\pi f_kB_k\,(1+\bar
g)$, where $\bar g$ is the average of $g(\phi_1)$ over the breath. Every breath has the
same phase-to-time map, so $\bar g$ is the same for every breath. The window ratio
\eqref{eq:r} is the sum of these advances over $K$ breaths divided by $2\pi K$, which is
the unmodulated ratio times $1+\bar g$. By \eqref{eq:interval} the decision of
\eqref{eq:drift} depends on the window only through this ratio.
\end{proof}

If the respiratory phase runs uniformly in time, a sinusoidal modulation has $\bar g=0$
and leaves the ratio distribution unchanged. Otherwise $\bar g$ is a small constant that
rescales the ratios by a few percent, and the chance rate changes accordingly. When the
heart rate wanders within a breath, or the breaths map phase to time differently, the
factor $1+\bar g$ varies from window to window, more so for a deeper modulation. The
lock rate is still the Farey rate of the ratio distribution that results.

Fig.~\ref{fig:regime}(c) tests the proposition on simulated rhythms in which the
respiratory phase modulates the heart rate sinusoidally, with a depth up to one half.
The breaths are irregular, inspiration takes two fifths of each breath, and the heart
rate also wanders by a few percent per breath. The lock rate at five and ten breaths per
window is drawn against the modulation depth, with the Farey rate of the simulated ratio
distribution. With this breath map the modulation averages to a negative constant over
the breath, and the mean ratio falls by six percent at the largest depth. The lock rate
stays at the Farey rate of the rescaled distribution at every depth.

The range criterion does respond to modulation, because a modulation aligned with the
breath makes the beat intervals vary in step with it. A shift of the breathing in time
destroys this pattern, so modulation can raise the range rate of a genuine pairing above
its shifted null without any locking. In the same simulation, with a tolerance of half a
cycle, the range rate at moderate depths is several times its shifted null. The effect
is still small when the ratio wanders by a few percent per breath. The rate stays below
one window in 300 at five breaths per window and is zero at ten. A drift count carries
no information about respiratory modulation, and a pairing can lock at the chance rate
while the two rhythms are coupled in this way. A lock count detects only a coupling that
pulls the ratio toward a fraction and holds it there, which changes the ratio
distribution itself.

\section{Recordings}
\label{sec:data}
The Fantasia database \cite{iyengar1996,goldberger2000} holds two-hour recordings of
electrocardiogram and respiration from healthy subjects at supine rest, with verified
beat annotations. Ten recordings were used, five from young and five from elderly
subjects. The respiratory phase was taken from the Hilbert transform of the respiration
signal after a bandpass filter from 0.05 to 0.7~Hz. The breath starts are the upward
crossings of this phase through multiples of a full cycle. The heartbeat phase advances
by a full cycle at each annotated normal beat and linearly between beats.
Windows of $K$ breaths
slide by one breath over each recording, and the detector of Section~\ref{sec:model}
searches the fractions with denominators up to ten between two and eight beats per
breath.

The genuine pairings are the ten recordings. Each null pairing joins the breathing of a
subject with the same subject's heartbeat, shifted in time and wrapped around the end of
the recording. The shifts are 40 equally spaced fractions of the recording, so each
subject has 40 shifted pairings. A shift keeps both rhythms and their rates and removes
the coupling between them.

\begin{figure*}[!t]
\centering
\includegraphics[width=0.78\textwidth]{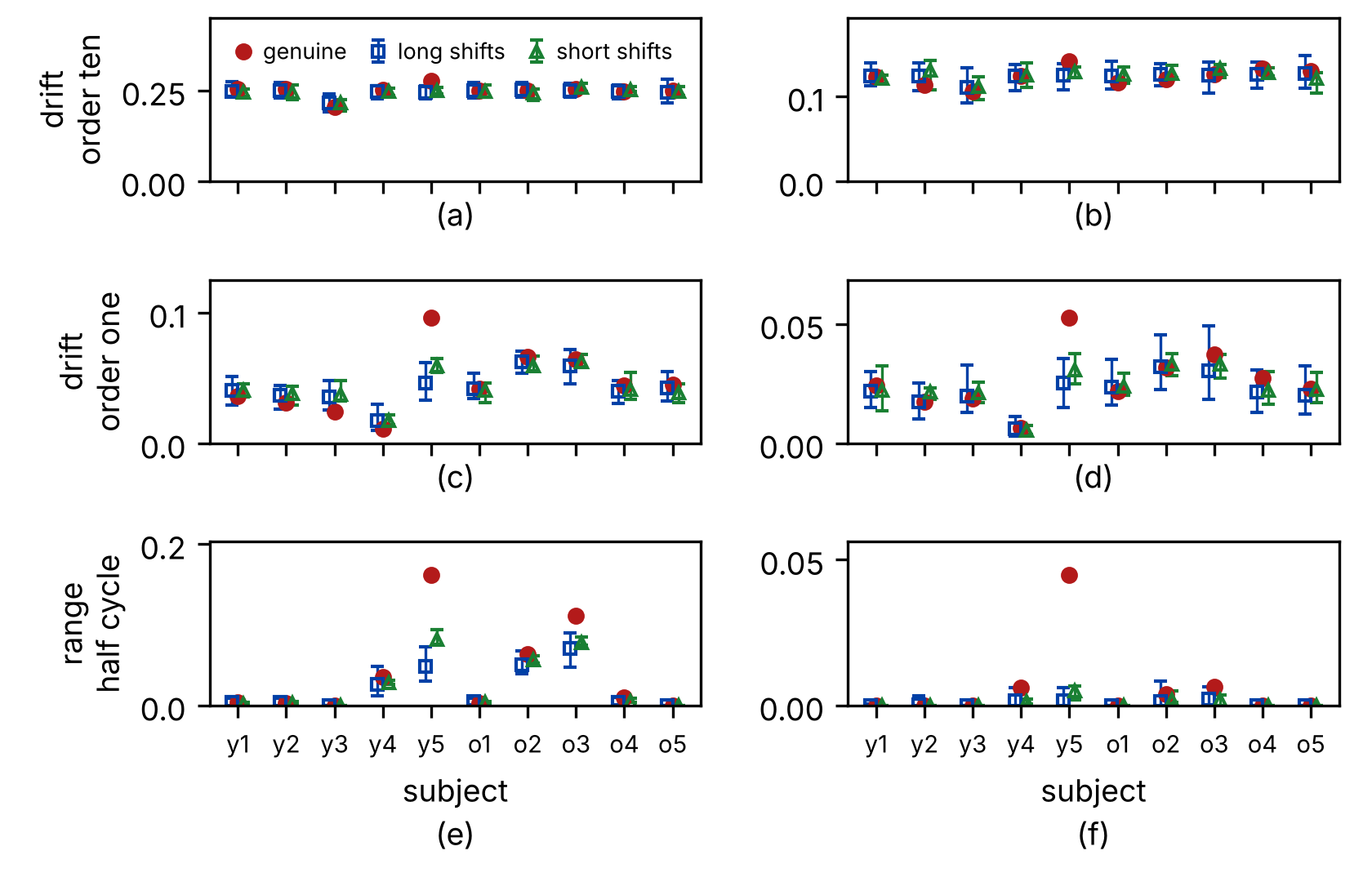}
\caption{Fraction of windows declared locked for the ten Fantasia subjects, five young
and five elderly. Filled circles are the genuine pairing, and open squares are the mean
of the 40 long shifted pairings of the same subject. Open triangles are the mean of the
six pairings shifted by one to two minutes, and the bars run over the shifts. (a), (b)
Drift criterion at order ten and a tolerance of a tenth of a cycle, for five and ten
breaths per window. (c), (d) Drift criterion at order one, same tolerance and window
lengths. (e), (f) Range criterion at a tolerance of half a cycle, same window lengths.}
\label{fig:data}
\end{figure*}

Fig.~\ref{fig:data}(a) and (b) show the fraction of windows that the drift criterion
locks for every subject, at five and ten breaths per window. The search has order ten
and a tolerance of a tenth of a cycle. The genuine pairing is shown with its 40 shifted
pairings and with six pairings shifted by one to two minutes, which keep the slow drift
the two rates share. About a quarter of the windows lock at five breaths and an eighth
at ten, in the genuine and shifted pairings alike. The rates halve again at 20 breaths,
as \eqref{eq:asym} requires. As a check on the smoothing, and not on the null, the Farey
rate \eqref{eq:PM} was computed from a kernel estimate of the shifted pairings' ratio
density. It reproduces their lock rate to within a few percent.

The recordings lie in the fast regime, since the window ratio changes between
consecutive windows by far more than the intervals are wide. At five breaths per window
the change is about a quarter of a beat per breath, and up to a half in the most
irregular breather, against a largest half-width of $1/50$. At 20 breaths the change is
about $1/15$, against $1/200$. The factor $\tau$ of \eqref{eq:var} was estimated from
the indicator series of the shifted pairings, with the lag sum cut at four window
lengths, beyond which the sample correlations are noise. It is close to one at every
window length, so the count behaves as a binomial count. The epochs are little longer
than one window at every denominator, as they are for the pairings of different subjects
in Fig.~\ref{fig:regime}(b).

The test \eqref{eq:z} takes $P_M$ and $\tau$ for each subject from its shifted pairings,
and it is calibrated by applying it to each shifted pairing against the other 39. Over
the 40 shifts, ten subjects and three window lengths, the null values of $z$ have mean
near zero and standard deviation one. Their absolute value has a 95th percentile near
two and a largest value near four. Among the genuine pairings, one young subject reaches
three at five breaths per window and two at ten. Two others reach 2.5 at 20 breaths, and
the remaining values lie within two at every window length. In 30 such tests the null
produces one or two values beyond its 95th percentile, so the values near 2.5 are what
chance supplies. Only the first subject, at five breaths per window, stands clearly
above its own shifted pairings, at three times their spread.

The first search ran up to order ten. For a chance rate of a few percent, the design
rule of Section~\ref{sec:disc} gives an order of one or two at five breaths and this
tolerance. The same subjects were searched again at order one, at every window length,
after the order-ten search. Fig.~\ref{fig:data}(c) and (d) show this second count, whose
chance rate is about a sixth of the order-ten value. In the first search the excess of the young subject was three times the null spread at five
breaths per window. It is now about six times the null spread at five breaths and five times
at ten. This subject lies above all its long and short shifts at both window
lengths, and no other subject stands more than twice the null spread above its null. The
count has power when the search order is small.

Fig.~\ref{fig:data}(e) and (f) show the same recordings under the range criterion at a
tolerance of half a cycle, the widest band a synchrogram reading would accept. The Farey
rate only bounds the chance rate of this criterion, so the shifted pairings supply that
rate directly. It is zero or near zero in half the subjects and up to a tenth of the
windows in the others, and it depends on the shift length. The same young subject locks
about a sixth of its five-breath windows, where its long shifts lock $1/20$, and one in
22 of its ten-breath windows, where they lock one in 500. The excess stands above all 40
long shifts at both window lengths, and one in 41 is the smallest rank a single test can
attain. At five breaths the null rate of the subject's own shifts varies by a factor of
two from shift to shift. Dropping the windows within three minutes of the wrap changes
nothing.

The excess remains when the respiratory phase is taken from the peaks of the respiration
signal. It also remains when the filter band is narrowed to 0.1 to 0.5~Hz or widened to
0.03 to 1~Hz. In each case the subject's lock rate is more than 1.5 times that of its
largest long shift at five breaths, and more than three times at ten. A slow drift that
the two rates share accounts for about a third of the excess at five breaths. The long
shifts remove this drift, while the short shifts keep it. Compared with the short
shifts, the subject still locks about twice as often at five breaths and about nine
times as often at ten.

Permuting the beat intervals of the genuine pairing at random within consecutive blocks
of 15 beats keeps the local heart rate and moves every beat off its place in the breath.
After this permutation the rate at five breaths hardly changes, and the rate at ten
stays well above its null. The range criterion is thus not seeing beats held at fixed
respiratory phases in this subject. It sees the heart rate held at three times the
breathing rate over windows of a few breaths, with both rhythms regular. At five
breaths, three elderly subjects rank first or second among their genuine and 40 long
shifted pairings, where chance alone puts about one subject in 20. The two criteria
agree, in line with the earlier findings of weak and intermittent locking at rest
\cite{schafer1999,toledo2002}. For the young subject the shifts establish that the two
rhythms are coordinated in time, but they do not identify the mechanism. A long shift
removes a slow forcing shared by both rhythms together with any direct coupling, so it
cannot tell the two apart.

\begin{figure*}[!t]
\centering
\includegraphics[width=\textwidth]{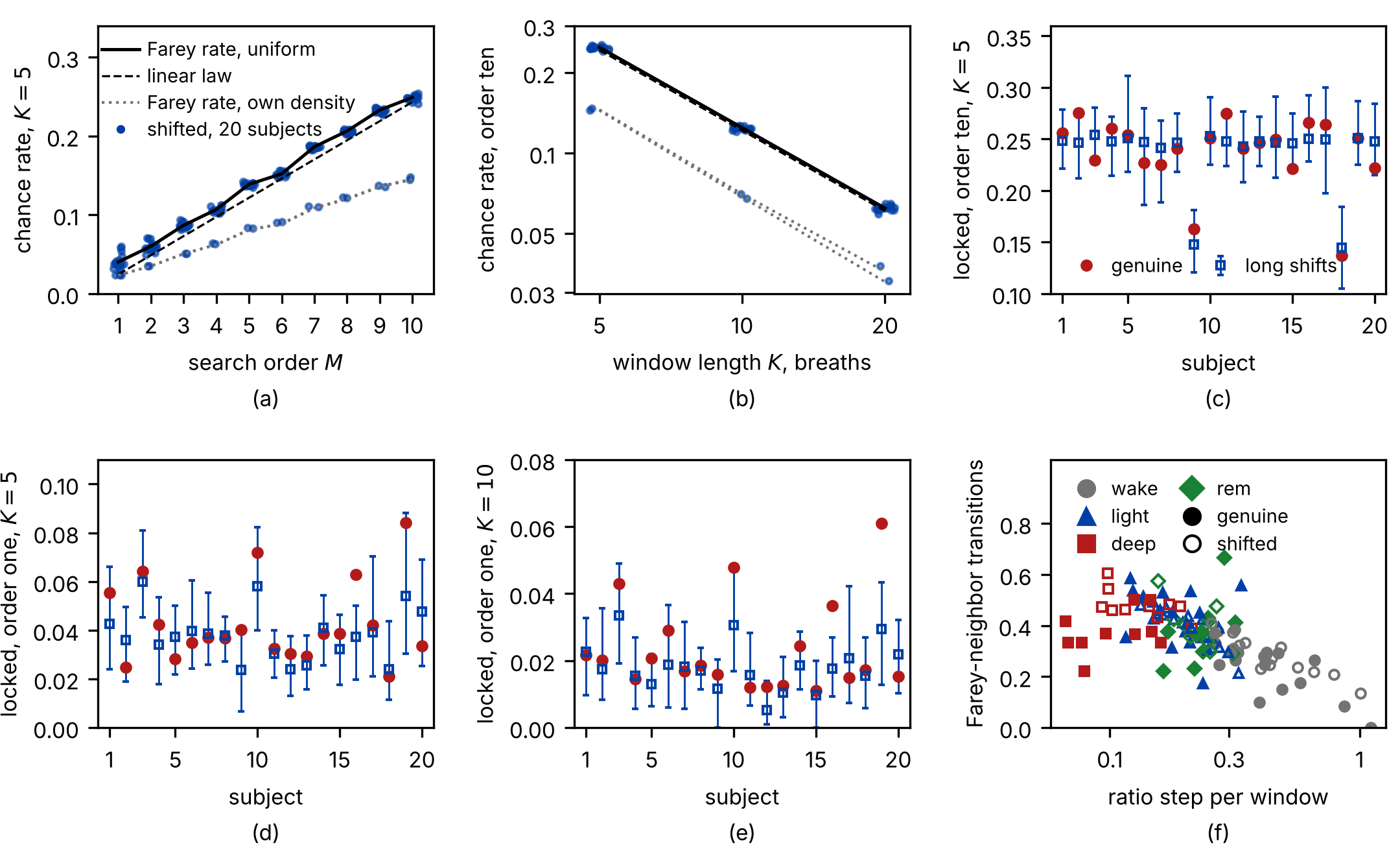}
\caption{(a) Chance rate of the drift criterion against the search order at five breaths
per window, for the shifted pairings of the 20 CEBS subjects (points). The curves are
the Farey rate for a ratio spread evenly between two and eight beats per breath (solid)
and its linear law (dashed). The dotted curves are the Farey rate of the two subjects
with narrow ratio densities. (b) The same at order ten against the window length. (c) Fraction of windows locked at order ten and five breaths for every subject. Filled
circles are the genuine pairing, open squares are the mean of its 40 long shifts, and bars
run over the shifts. (d), (e) The same at order one for five and ten breaths. (f) Fraction of
transitions that join Farey neighbors against the mean step of the window ratio, at
order ten and five breaths, for every polysomnographic recording and sleep stage. Filled
symbols are genuine pairings, and open symbols are the mean of ten shifts, each at its own step. The tolerance
is a tenth of a cycle throughout.}
\label{fig:cohorts}
\end{figure*}

\emph{A second cohort at rest.} The Combined Measurement of ECG, Breathing and
Seismocardiograms (CEBS) database \cite{garcia2013,goldberger2000} holds recordings of
20 healthy adults. They lay supine and awake for 50 minutes while listening to music.
The electrocardiogram and respiration are sampled at 5~kHz. The beats come from a
standard QRS detector, and the respiratory phase comes from the same filter and
transform as above. Fig.~\ref{fig:cohorts}(a) and (b) compare the formula with the
chance rates measured on the shifted pairings of the 20 subjects. The rate is drawn
against the search order at five breaths per window in Fig.~\ref{fig:cohorts}(a), and
against the window length at order ten in Fig.~\ref{fig:cohorts}(b). The curves are the
Farey rate of a ratio spread evenly and its linear and inverse limits, with nothing
fitted. For 18 subjects the measured rates lie within a few percent of the exact Farey
rate, from order five upward and at every window length tested. They follow even its
small step from order five to six, where the sixth denominator adds only two reduced
fractions per unit interval. The relative differences are larger at the lowest orders,
where the rate itself is small. The other two subjects have narrow ratio densities, and
their rates fall below this curve. The formula evaluated with each subject's own
density, drawn dotted, gives their rates.

Fig.~\ref{fig:cohorts}(c) shows the genuine and shifted rates at order ten and five
breaths for every subject. The genuine pairings sit at their shifted rates, and no
subject stands above all 40 shifts at order ten at more than one window length.
Fig.~\ref{fig:cohorts}(d) and (e) show the count at order one at five and ten breaths.
One subject stands above all 40 shifts at both window lengths, at close to four times
the null spread, as one Fantasia subject also stood above all of its shifts. A second
subject does so at ten breaths and falls one shift short at five. A third barely exceeds
its largest shift at five breaths and sits inside the null at ten. The range criterion
at half a cycle finds the first two of these subjects above the largest of their long
and short shifts at ten breaths. At five breaths it also flags a subject with no
order-one excess, whose two rhythms are both regular near four beats per breath. At the
shortest window, this criterion flags regular rhythms near a fraction as readily as
locking.

Of the two subjects below the curve in Fig.~\ref{fig:cohorts}(a), one has a regular
heartbeat and the other an irregular beat series. Both electrocardiogram leads show the
same irregular beats, so the irregularity comes from the heart and not from the
recording. This subject could not be tested further, because too few of its windows are
free of irregular intervals. The database notes ectopic beats in one other subject,
whose rates lie on the curve. Dropping the windows that hold an ectopic beat changes
those rates by less than a tenth of their value.

\emph{Sleep.} The MIT-BIH Polysomnographic database \cite{ichimaru1999,goldberger2000}
holds 18 overnight recordings of 16 men evaluated for sleep apnea, with
electrocardiogram and a respiration signal. Sleep stages are scored every 30 seconds,
and apnea and hypopnea events are marked. A window is kept only when it lies wholly
within one stage and wholly outside the marked events. The kept windows are grouped into
wake, light sleep, deep sleep and rapid eye movement sleep. The steps, transitions and
epochs are counted only between consecutive windows of one uninterrupted segment.

Fig.~\ref{fig:cohorts}(f) shows how often a transition between distinct reported ratios
joins Farey neighbors, for every recording and sleep stage. This fraction is drawn
against the mean step, the average change of the window ratio from one window to the
next, for the genuine pairing and for ten shifted pairings. The step falls from about
four tenths of a beat per breath in wake to a tenth in deep sleep. Even in deep sleep it
is about three times the widest interval of order ten, so these recordings are not in
the slow regime of Propositions~\ref{prop:trans} and \ref{prop:epoch}. The chance epochs
stay at about one window in every stage. The neighbor fraction rises as the step
shrinks, from about three in ten in wake to four in ten in sleep, and the shifted
pairings rise with it. The Farey order of the reported ratios is a property of how the
ratio moves and not of coupling. The lock rate at order ten matches the shifted rate on
average in every stage. Of the 53 recording and stage values, seven lie outside the
range of their ten shifts, three of them in deep sleep. The deep-sleep result rests on
the ten recordings that hold enough of it.


\section{Discussion}
\label{sec:disc}
The Farey rate turns the search parameters of a locking study into a chance level. Consider a study that searches the ratios up to order $M$, with windows of $K$ cycles
and a tolerance of $\delta$ cycles. When the ratio is spread evenly over the range,
about $12\delta M/(\pi^2K)$ of the windows should lock by chance, and \eqref{eq:PM}
gives the exact value when it is not. Evidence of coupling is the excess over that
level, judged against pairings of the same rhythms that carry no coupling. These
pairings supply the ratio density, the chance level and the scatter of the count. The formula also guides the design of the search. For a target chance rate $\alpha$, the order should be the largest $M$ for which the first sum in \eqref{eq:linear} does not exceed $\alpha$. At large orders this limit is close to $\pi^2K\alpha/(12\delta)$. At five to ten breaths per window and a tolerance of a tenth of a cycle, a chance rate of a few percent allows only the first few denominators.

The two criteria answer different questions. The drift criterion tests the average ratio
over the window, and uncoupled rhythms pass it at the Farey rate. The range criterion
tests whether the phases stay locked beat by beat, and uncoupled rhythms at rest rarely
pass it. The formula gives only an upper bound for this second chance rate, so shifted
pairings must supply it, and it depends on the length of the shift. Respiratory
modulation can also raise the range rate of a genuine pairing without any locking. A
locking study should therefore search a low order and report its count beside the Farey
rate. For a beat-by-beat criterion it should report the shifted null and the length of
the shift.

In the recordings analyzed here the window ratio moves by more than the Farey intervals
from one window to the next, both at rest and in sleep. Under paced breathing or steady
running it may move slowly, and Propositions~\ref{prop:trans} and \ref{prop:epoch} then
describe what chance produces. Epochs become longer, with lengths in proportion to
$1/n$, and the reported ratios pass through the intermediate fractions in Farey order.
Neither pattern is evidence of coupling in a slowly varying record. The recordings cover
supine rest, and sleep in patients evaluated for apnea, so the locking found in one
subject in ten says nothing about paced breathing or exercise. The formula does not
replace the shifted pairings, which are the standard control \cite{toledo2002}. It gives
the chance rate for a given ratio density, and only the shifted pairings give the ratio
density of uncoupled rhythms.

\section{Conclusion}
\label{sec:concl}
The detector studied here declares two rhythms locked at a ratio of small integers when
their generalized phase difference drifts by less than a tolerance over a window. The
Farey sequence fixes its chance rate in closed form, as the probability of a union of
intervals around the Farey fractions. The rate grows linearly with the order and the tolerance and falls inversely with the window length. It divides among the denominators in proportion to $\varphi(n)/n$ and reaches one at the Dirichlet order. The same intervals give the mean
count, and with the autocorrelation of the lock indicators they give its variance. They
also give the Farey-neighbor succession of reported ratios under slow drift and the
shortening of chance epochs with the denominator.

In resting recordings of electrocardiogram and respiration, a quarter of the five-breath
windows lock at order ten, for the genuine and the time-shifted pairings alike. A count
test calibrated on the shifted pairings finds a weak excess in one of ten subjects. A
second search at order one, the low order the formula leads to, finds that subject well
above its null. The range criterion, whose chance rate is small, finds this subject's
heart rate held at three times the breathing rate over windows of a few breaths.

In a second cohort at rest, 18 of the 20 subjects lock at the rate the formula gives for
an evenly spread ratio, with nothing fitted. One subject of this cohort stands above its
null at order one at both window lengths. In overnight recordings of patients evaluated
for apnea, the ratio moves fast against the intervals in every sleep stage, so chance
epochs are short both awake and asleep. Respiratory modulation of the heart rate enters
the chance rate of the count only by rescaling the ratios.

For the drift detector and a specified ratio density, the formula gives explicitly the
chance rate that earlier studies could only count from surrogates. When uncoupled
pairings supply that density, it sets the search order, window length and tolerance of a
study. The study can then state its evidence as a count beside a chance count. The
formula does not replace the uncoupled pairings, and it only bounds the chance rate of
the range criterion, which the pairings supply.

\begin{acknowledgments}
AI tools were used mainly for editorial assistance including proofreading, literature
search and language refinement. All theoretical developments, derivations and
conclusions are the author's work.
\end{acknowledgments}

\section*{Author Declarations}
\subsection*{Conflict of Interest}
The author has no conflicts to disclose.

\section*{Data Availability}
The electrocardiogram and respiration recordings analyzed in this paper are the
Fantasia database \cite{iyengar1996}, the CEBS database \cite{garcia2013} and the
MIT-BIH Polysomnographic database \cite{ichimaru1999}, all publicly available from
PhysioNet \cite{goldberger2000}.

\end{document}